\documentclass[aps,prb,reprint,superscriptaddress,longbibliography]{revtex4-2}

\usepackage[utf8]{inputenc}
\usepackage[T1]{fontenc}
\usepackage[english]{babel}

\usepackage{graphicx}
\graphicspath{{Images/}}
\usepackage{xcolor}
\usepackage{bm}
\usepackage{amsmath,amssymb,amsthm}
\usepackage{comment}
\usepackage{booktabs}
\usepackage{array}
\usepackage{colortbl}
\usepackage{longtable}
\usepackage{hyperref}

\begin{document}

\title{Electron localization and near-infrared absorption in WO$_{3-x}$ thin films}

\author{Hao Chen}
\thanks{These authors contributed equally to this work.}
\affiliation{Dipartimento di Fisica, Politecnico di Milano, Piazza Leonardo da Vinci 32, I-20133 Milano, Italy}

\author{Matteo Borghesi}
\thanks{These authors contributed equally to this work.}
\affiliation{Dipartimento di Fisica, Politecnico di Milano, Piazza Leonardo da Vinci 32, I-20133 Milano, Italy}

\author{Marco Faverzani}
\affiliation{Dipartimento di Fisica, Politecnico di Milano, Piazza Leonardo da Vinci 32, I-20133 Milano, Italy}

\author{Alessandro Chiasera}
\affiliation{Institute of Photonics and Nanotechnologies (IFN CNR, CSMFO Laboratory) and FBK Photonics Unit, Via alla Cascata 56/C, Povo, 38123 Trento, Italy}

\author{Stefano Varas}
\affiliation{Institute of Photonics and Nanotechnologies (IFN CNR, CSMFO Laboratory) and FBK Photonics Unit, Via alla Cascata 56/C, Povo, 38123 Trento, Italy}

\author{Lara P\"atzold}
\affiliation{Institute of Physics II, University of Cologne, 50937 Cologne, Germany}

\author{Petra~Becker}
\affiliation{Sect. Crystallography, Institute of Geology and Mineralogy, University of Cologne, 50937 Cologne, Germany}

\author{Julia K\"uspert}
\affiliation{ESRF, The European Synchrotron, 71 Avenue des Martyrs, CS40220, 38043 Grenoble Cedex 9, France}

\author{Alessandro Puri}
\affiliation{CNR-IOM-OGG, c/o ESRF, LISA CRG, 71 Avenue des Martyrs, CS40220, 38043 Grenoble Cedex 9, France}
\affiliation{Department of Physics and Astronomy Alma Mater Studiorum – Università di Bologna Viale C. Berti Pichat 6/2, 40127 Bologna, Italy
}

\author{Paolo Biagioni}
\affiliation{Dipartimento di Fisica, Politecnico di Milano, Piazza Leonardo da Vinci 32, I-20133 Milano, Italy}

\author{Christoph~J.~Sahle}
\affiliation{ESRF, The European Synchrotron, 71 Avenue des Martyrs, CS40220, 38043 Grenoble Cedex 9, France}

\author{Francesco d'Acapito}
\affiliation{CNR-IOM-OGG, c/o ESRF, LISA CRG, 71 Avenue des Martyrs, CS40220, 38043 Grenoble Cedex 9, France}

\author{Markus Gr\"uninger}
\affiliation{Institute of Physics II, University of Cologne, 50937 Cologne, Germany}
\date{\today}

\author{Silvia Maria Pietralunga}
\affiliation{Institute for Photonics and Nanotechnologies, National Research Council of Italy (CNR-IFN), Piazza Leonardo da Vinci 32, I-20133 Milano, Italy}

\author{Marco Moretti~Sala}
\affiliation{Dipartimento di Fisica, Politecnico di Milano, Piazza Leonardo da Vinci 32, I-20133 Milano, Italy}

\begin{abstract}
We investigate the relationship between local electronic structure and near-infrared (NIR) absorption in amorphous and polycrystalline WO$_{3-x}$ thin films using X-ray diffraction, W $L_3$-edge resonant inelastic X-ray scattering (RIXS), X-ray absorption spectroscopy (XAS), and optical spectroscopy. The RIXS maps resolve low-energy $d$--$d$ excitations and higher-energy ligand-to-metal charge-transfer features. Reproducing these maps by constrained non-negative matrix factorization requires a third spectral contribution, tentatively associated with W$^{5+}$-like environments, in addition to the measured WO$_2$ and WO$_3$ references for W$^{4+}$- and W$^{6+}$-like environments. Effective valences derived from the spectral weights agree closely with XAS for the amorphous films, whereas higher RIXS-derived effective valences in two polycrystalline films suggest a role for electron delocalization. Using RIXS spectral weights, a phenomenological intervalence charge-transfer model captures the main NIR absorption trends of the amorphous films. Within this model, a finite contribution associated with W$^{4+}$/W$^{6+}$ configurations is required to reproduce absorption when the W$^{5+}$ spectral weight is negligible. These results highlight the role of structural order in relating localized W electronic states to sub-bandgap optical absorption.
\end{abstract}

\maketitle

\section{Introduction}
\label{sec:introduction}

Tungsten oxide (WO$_{3}$) is a transition metal oxide of considerable scientific and technological interest, primarily due to its ability to accommodate substantial oxygen deficiency and form a range of reduced phases (WO$_{3-x}$). This structural flexibility enables substantial modulation of its electronic, optical and other defect-mediated properties. Consequently, WO$_{3}$ and its reduced derivatives have been widely explored for a range of advanced functional applications, including smart windows, gas sensors, and photocatalysis \cite{Advanced_Materials_2016}.

Crystalline WO$_3$ possesses a perovskite-like structure composed of corner-sharing WO$_6$ octahedra, whose distortions give rise to several polymorphs stable over different temperature ranges \cite{Granqvist1995Handbook}. The monoclinic $\gamma$-WO$_3$ phase is stable at room temperature and persists up to approximately 330~$^\circ$C. Oxygen deficiency can be accommodated through the formation of crystallographic shear planes and, at higher vacancy concentrations, pentagonal column arrangements \cite{Polaczek_1994}. Amorphous WO$_3$ consists of a similar network of WO$_6$ units, but with substantial bond-length and bond-angle disorder \cite{Wijs_1999}. A range of distorted octahedral configurations can coexist, giving rise to a disordered network containing defects such as dangling bonds, interstitials, and vacancies \cite{Gunnar_Niklasson}.

WO$_{3-x}$ is an indirect semiconductor with a band gap ranging from 2.60 to 3.25~eV, depending on structure and stoichiometry \cite{review_WO3}. Its valence band is primarily composed of O $2p$ states, whereas the conduction band is dominated by W $5d$ states, with substantial hybridization between the two \cite{Chatten,Gunnar_Granqvist}. Oxygen vacancies are the most common intrinsic defects in tungsten oxide and introduce excess electrons that can localize on neighboring W sites, producing W$^{5+}$ and, at larger reduction levels, W$^{4+}$ sites \cite{Gunnar_Niklasson}. The resulting defect states lie within the band gap, although their exact energy remains debated \cite{Wang_2011, Wang-Janotti, Corby2020}. While the degree of localization of vacancy-associated electrons in crystalline samples remains controversial \cite{Wang-Janotti}, amorphous WO$_{3-x}$ is generally described in terms of electrons localized on W sites as small polarons \cite{Lee}.

This defect chemistry strongly affects the optical response. With increasing oxygen-vacancy concentration, WO$_{3-x}$ undergoes a characteristic color evolution from yellow (WO$_3$) to blue (WO$_{2.9}$), purple (WO$_{2.72}$), and ultimately brown (WO$_2$) \cite{Yaqi_Zhang}. Sub-bandgap absorption in amorphous WO$_{3-x}$ is commonly attributed to optical excitation of small polarons through intervalence charge transfer (IVCT). In this picture, an electron localized at a metal site is stabilized by a local lattice distortion. Photon absorption transfers the electron to a neighboring site of different valence before the lattice can relax. Although the microscopic pathway remains under debate \cite{Guillén_2021}, the excitation energy ($h\nu$) reflects the cost of transferring the electron while the atomic positions remain adapted to the initial charge configuration. In the specific case of WO$_{3-x}$, the classical IVCT model attributes the optical absorption to small-polaron transfer between W$^{5+}$ and W$^{6+}$ sites \cite{Faughnan_1975b},
\begin{equation}
\mathrm{W}_{i}^{6+} + \mathrm{W}_{j}^{5+} + h\nu
\rightarrow
\mathrm{W}_{i}^{5+} + \mathrm{W}_{j}^{6+},
\end{equation}
whereas an alternative model assigns the absorption to transitions between W$^{4+}$ and W$^{5+}$ sites \cite{Bechinger_1997},
\begin{equation}
\mathrm{W}_{i}^{5+} + \mathrm{W}_{j}^{4+} + h\nu
\rightarrow
\mathrm{W}_{i}^{4+} + \mathrm{W}_{j}^{5+}.
\end{equation}
Subsequent work has suggested that the two channels need not be mutually exclusive. Granqvist proposed that W$^{5+}$/W$^{6+}$ hopping may dominate in well-oxidized films, with an additional W$^{4+}$/W$^{5+}$ contribution emerging with increasing oxygen deficiency \cite{GRANQVIST}. In contrast, Lee \textit{et al.} explicitly attributed the optical absorption to contributions from both types of transition \cite{lee1999electrochromic}. More recently, Guillén and Herrero investigated oxygen-deficient amorphous WO$_{3-x}$ and associated absorption features near 1.5 and 3.3~eV with W$^{5+}$- and W$^{4+}$-related electronic states, respectively \cite{Guillén_2021}. In particular, Guo \textit{et al.} found that, in their amorphous WO$_{3-x}$ system, intervalence optical absorption occurs predominantly along corner-sharing W$^{5+}$/W$^{6+}$ configurations, whereas W$^{4+}$-containing W$^{4+}$/W$^{5+}$ (and W$^{4+}$/W$^{6+}$) configurations are preferentially associated with edge-sharing geometries formed upon W--O bond breaking and were not identified as allowed IVCT pathways \cite{guo2021unprecedented}. Thus, while small-polaron IVCT provides a widely used description of sub-bandgap absorption in amorphous WO$_{3-x}$, the microscopic contribution of W$^{4+}$ depends not only on its population but also on the local structural environment.

An additional issue concerns optical contributions associated with W$^{4+}$/W$^{6+}$ site pairs. Berggren and Niklasson described the absorption spectra of reduced amorphous tungsten oxide in terms of spectral components associated with W$^{5+}$/W$^{6+}$, W$^{4+}$/W$^{5+}$, and W$^{4+}$/W$^{6+}$ configurations
\cite{berggren2006optical}. In their Li-intercalated amorphous films, these components were centered at approximately 1.4, 3.37, and 2.45--2.70~eV, respectively. The latter two assignments were less certain; however, the characteristic energies cannot in general be regarded as universal properties of the corresponding formal-valence pairs. For the W$^{4+}$/W$^{6+}$ component, two distinct microscopic electronic processes can be envisaged: i) a one-photon one-electron IVCT process, in which transfer of one electron from W$^{4+}$ to W$^{6+}$ produces two W$^{5+}$ sites,
\begin{equation}
\mathrm{W}_{i}^{4+} + \mathrm{W}_{j}^{6+}  + h\nu
\rightarrow
\mathrm{W}_{i}^{5+} + \mathrm{W}_{j}^{5+},
\end{equation}
and ii) a genuinely one-photon two-electron excitation,
\begin{equation}
\mathrm{W}_{i}^{4+} + \mathrm{W}_{j}^{6+} + h\nu
\rightarrow
\mathrm{W}_{i}^{6+} + \mathrm{W}_{j}^{4+}.
\end{equation}
In the independent-particle approximation, a pure one-photon double excitation has vanishing electric-dipole oscillator strength because
the dipole operator is a one-particle operator
\cite{dar2023oscillator}. Electron correlation can nevertheless admix optically allowed singly excited configurations into states with substantial double-excitation character, thereby giving them a finite one-photon oscillator strength. One-photon two-electron
transitions have indeed been observed in strongly correlated atomic systems under conditions of strong configuration interaction
\cite{togawa2020observation}.

The optical response should therefore be discussed more generally in terms of the populations and local environments of W$^{4+}$, W$^{5+}$, and W$^{6+}$ sites. Their relative populations determine the availability of different local electronic configurations and are consequently expected to influence the sub-bandgap response. In crystalline WO$_{3-x}$, the situation is further complicated by the increased tendency toward electron delocalization and conduction-band-like carrier states associated with oxygen vacancies~\cite{Wang2018CarrierAbsorption}. Disentangling these effects therefore requires an independent probe of the W electronic states and of the degree of electron localization, to be correlated with the optical response.

Here we use resonant inelastic X-ray scattering (RIXS) to provide such an independent probe. W $L_3$ edge RIXS is sensitive to bulk electronic excitations with element and orbital selectivity~\cite{Ament2011}, allowing us to track the evolution of localized W $5d$ states and their relation to the W valence configurations across the WO$_{3-x}$ series. Previous resonant inelastic X-ray studies have focused mainly on stoichiometric or slightly oxygen-deficient crystalline WO$_3$ \cite{Johansson_2016,Wach_2020}, while W $L_{2,3}$ edge resonant X-ray emission measurements have investigated the occupied and unoccupied $5d$ electronic structure of tungsten oxides with different formal W valences \cite{Smolentsev}. Strongly reduced amorphous WO$_{3-x}$ films, however, remain unexplored. We therefore combine W $L_3$ edge RIXS with complementary structural, spectroscopic, and optical measurements and advanced data-analysis methods to identify signatures of electron localization, resolve contributions associated with different W electronic environments, and establish how these evolve with stoichiometry and crystallinity and correlate with the near-infrared (NIR) optical response.
\section{Experimental methods}
\label{sec:experimental_methods}

\subsection{Thin-film preparation}
\label{sec:Film_preparation}

WO$_{3-x}$ films were deposited by non-reactive radio-frequency (RF) sputtering on (100)-oriented silicon substrates (for RIXS and XAS characterizations) and on SiO$_2$ substrates (for the optical characterization), following a recipe detailed elsewhere \cite{Hao_2021}. In the customized RF-sputtering system (RF = 13.56~MHz), a stoichiometric WO$_3$ target with 99.95\% purity was positioned at a distance of 25~cm from the substrate. Both the target and substrate temperatures were kept close to room temperature throughout the process. During deposition, the working Ar pressure was maintained at approximately $5.1 \times 10^{-1}$~Pa, and the RF power was set to 80~W.

The as-deposited films were compact, amorphous, and sub-stoichiometric. Fabricated films to be characterized by RIXS were 200 nm-thick, as measured during deposition using an integrated and calibrated piezoelectric quartz crystal microbalance. After deposition, the films were divided into several portions. One portion was retained in the as-deposited state, while the remaining films were subjected to thermal annealing in a conventional rapid thermal processor (RTP-150-HV) equipped with inert and reactive gas lines to tailor the tungsten oxidation state and oxygen stoichiometry. Annealing was performed at temperatures below and above the crystallization threshold of WO$_{3-x}$ \cite{ozkan2003,parreira2007} in three different atmospheres: dry air at atmospheric pressure, pure N$_2$ ($10^5$~Pa), and vacuum ($10^{-1}$~Pa). The heating rate was fixed at 1~$^\circ$C/s, whereas cooling followed an approximately exponential temperature decay with a nominal initial cooling rate of 75~$^\circ$C/s. The annealing duration was 8 h for all samples, except for those crystallized in air and vacuum, which were annealed for 4 h. The samples investigated in this work are listed in Table~\ref{table:sample_classification}, where they are categorized as either amorphous or polycrystalline and labeled according to the X-ray diffraction characterization presented in Sec.~\ref{sec:Exp_results}. Because annealing temperature, atmosphere, and duration are not varied independently for all samples, the sample set should be regarded as representative of different structural and reduction regimes rather than as a complete factorial series.

In addition, WO$_2$ and WO$_3$ powders were measured as representative references for reduced and fully oxidized tungsten environments, respectively. The former was obtained by finely grinding a WO$_2$ single crystal in a mortar, while the latter was commercially available.

\begin{table}[b]
    \caption{Annealing conditions and structural characterization of the investigated WO$_{3-x}$ thin films. The sample labels indicate the annealing atmosphere (V: vacuum, N: nitrogen, A: air) and temperature. As-dep denotes the as-deposited film.}
    \label{table:sample_classification}
    \begin{ruledtabular}
    \begin{tabular}{lccc}
    Label & ann.\ temp. ($^\circ$C) & ann.\ atm. & XRD \\
    \hline
    V-650 & 650 & vacuum & polycrystalline \\
    V-400 & 400 & vacuum & amorphous \\
    As-dep & -- & -- & amorphous \\
    N-400 & 400 & N$_2$ & amorphous \\
    N-650 & 650 & N$_2$ & polycrystalline \\
    A-300 & 300 & air & amorphous \\
    A-400 & 400 & air & polycrystalline \\
    \end{tabular}
    \end{ruledtabular}
\end{table}

\subsection{XRD measurements}
\label{sec:XRD_measurements}

X-ray diffraction (XRD) measurements were carried out using a PANalytical X'Pert PRO diffractometer in the $\theta$--$2\theta$ geometry with Cu K$\alpha$ radiation ($\lambda = 1.5406~\text{\AA}$) to characterize the phase evolution and crystallization behavior of the WO$_{3-x}$ thin films upon post-deposition thermal treatment.

\subsection{Optical absorption measurements}
\label{sec:Optical_absorption}

Optical transmittance $T(\lambda)$ and reflectance $R(\lambda)$ spectra of the samples deposited on SiO$_2$ were acquired using a Bruker Invenio Fourier-transform infrared (FTIR) spectrometer. The absorption coefficient was estimated from the measured transmittance and reflectance using the approximate relation:
\begin{equation}
\alpha(\lambda) \approx - \frac{1}{d}\ln\left[\frac{T(\lambda)}{1-R(\lambda)}\right]
\end{equation}
where $d$ is the film thickness, as extracted by cross-sectional SEM imaging.

\subsection{XAS measurements}
\label{sec:XAS_measurements}

X-ray absorption spectroscopy (XAS) measurements at the W $L_3$ edge of WO$_{3-x}$ thin films were performed at beamline BM08 LISA-CRG \cite{DAcapito2019LISA} of the ESRF -- the European Synchrotron in Grenoble, France. The incident beam was monochromatized using a Si(111) double-crystal monochromator, with a relative energy resolution of $1.3 \times 10^{-4}$. The X-ray beam impinged on the sample at a grazing incidence angle of $2^\circ$ relative to the film surface. The X-ray absorption signal was collected using a silicon drift detector (in fluorescence mode) in a $90^\circ$ detection geometry. All measurements were conducted at room temperature under a low-vacuum environment.

\subsection{RIXS measurements}
\label{sec:RIXS_measurements}

RIXS measurements were performed at beamline ID20 of the ESRF -- the European Synchrotron in Grenoble, France. The experiments were conducted in a grazing-incidence geometry (approximately $1^\circ$) in order to enhance the film contribution. A scattering angle of $90^\circ$ was selected to minimize off-resonant elastic scattering and improve the detection of inelastic features. The incident beam was monochromatized using a Si(111) double-crystal monochromator and a Si(311) channel-cut post-monochromator, with a relative energy resolution of $2.6 \times 10^{-5}$, while energy analysis of the scattered photons was carried out using a diced Si(111) analyzer with a 1~m radius of curvature, resulting in a final energy resolution of approximately 0.33~eV~\cite{MorettiSala2013,MorettiSala2018}. All measurements were performed at room temperature and under a low-vacuum environment.

\subsection{Data pre-processing and non-negative matrix factorization}
\label{sec:NMF_methods}

The elastic line of RIXS spectra was fitted to a Gaussian curve and its center was set to zero energy loss. A constant background, estimated from the energy gain side of the spectrum, was subtracted from the full spectrum. The spectra were then linearly interpolated onto a common energy-loss grid from 1.00 to 19.50~eV with a spacing of 0.25~eV, matching the original sampling step. A RIXS map is then constructed by stacking RIXS spectra taken at different incident photon energies from 10.2050 to 10.2145~keV in 0.5~eV steps, and represented by a matrix $Y(E_\mathrm{in},E_\mathrm{loss})$ of 1500 elements.

The RIXS maps were analyzed by error-weighted, reference-constrained non-negative matrix factorization (NMF) and approximated as the linear combinations of multiple, fundamental RIXS maps $M_q(E_\mathrm{in},E_\mathrm{loss})$, i.e., 
\begin{equation}
Y^s(E_\mathrm{in},E_\mathrm{loss})\approx \widehat{Y}^s(E_\mathrm{in},E_\mathrm{loss}) = \sum_{q}f_q^s M_{q}(E_\mathrm{in},E_\mathrm{loss})
\label{eq:rixs_model}
\end{equation}
where $f_q^s\geq 0$ are sample-dependent non-negative spectral weights, normalized such that $\sum_q f_q^s=1$. All $M_q$ components were constrained to be non-negative and to have unit mean over the fitting domain; moreover, $M_4$ and $M_6$ maps were constrained to the measured powder WO$_2$ and WO$_3$ RIXS maps, as representatives for the RIXS response of W$^{4+}$ and W$^{6+}$, respectively. A third component, $M_5$, and the spectral fractions of all seven films were jointly optimized by minimizing the weighted least-squares objective
\begin{equation}
\mathcal{L}=\sum_{s}\sum_{E_\mathrm{in},E_\mathrm{loss}}\frac{\left[Y^{s}(E_\mathrm{in},E_\mathrm{loss})-\widehat{Y}^{s}(E_\mathrm{in},E_\mathrm{loss})\right]^2}{\sigma_{s}^{2}(E_\mathrm{in},E_\mathrm{loss})},
\label{eq:weighted_rixs}
\end{equation}
where $\sigma_{s}(E_\mathrm{in},E_\mathrm{loss})$ is the propagated, normalized experimental uncertainty at each intensity point in the RIXS map. Reconstruction quality was assessed using
\begin{equation}
R_s^2=1-\frac{\sum_{E_\mathrm{in},E_\mathrm{loss}}\left[Y^{s}(E_\mathrm{in},E_\mathrm{loss})-\widehat{Y}^{s}(E_\mathrm{in},E_\mathrm{loss})\right]^2}
{\sum_{E_\mathrm{in},E_\mathrm{loss}}\left[Y^{s}(E_\mathrm{in},E_\mathrm{loss})-\bar{Y}^{s}\right]^2},
\label{eq:rixs_r2}
\end{equation}
where $\bar{Y}^s$ is the mean RIXS intensity of sample $s$.

\section{Experimental results}
\label{sec:Exp_results}

\begin{figure}[t]
    \centering
    \includegraphics[width=\linewidth]{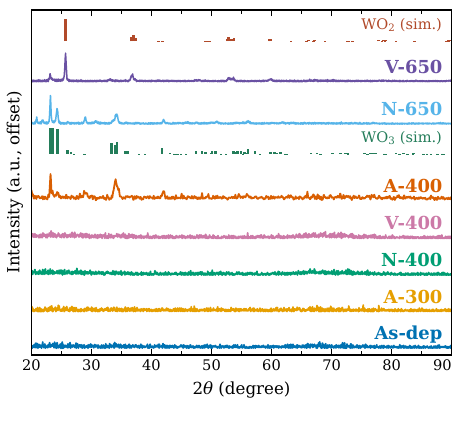}
    \caption{X-ray diffraction patterns of the WO$_{3-x}$ thin films, vertically offset for clarity. Simulated diffraction patterns of monoclinic WO$_2$ and WO$_3$ are shown as sticks.}
    \label{fig:XRD_patterns}
\end{figure}

\begin{figure}[t]
    \centering
    \includegraphics[width=\linewidth]{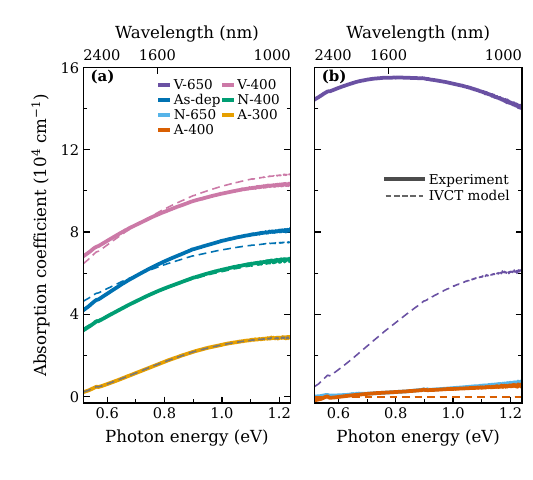}
    \caption{NIR absorption coefficients of (a) the amorphous V-400, As-dep, N-400, and A-300 and (b) the polycrystalline V-650, N-650 and A-400 films. Solid curves are measured spectra. Dashed curves show fits in (a) and predictions in (b) from Eq. \ref{eq:M3_model}. The optical coefficients were fitted only to the amorphous films.}
    \label{fig:absorption}
\end{figure}

The XRD patterns in Fig.~\ref{fig:XRD_patterns} reveal a clear evolution of the structural state of the WO$_{3-x}$ films upon post-deposition thermal treatment. The As-dep, A-300, N-400, and V-400 samples exhibit no distinct diffraction peaks, indicating that these films remain predominantly amorphous. In contrast, pronounced diffraction peaks are observed for the A-400 and N-650 samples, demonstrating the formation of polycrystalline phases. The diffraction peaks of both samples can be indexed to monoclinic WO$_3$ (PDF No. 01-075-2072)~\cite{Ueda1953}. The V-650 sample also exhibits a well-defined polycrystalline diffraction pattern; however, its diffraction peaks are consistent with monoclinic WO$_2$ (PDF No. 01-086-0134)~\cite{Bolzan1995}. These results indicate that thermal treatment promotes crystallization of the initially amorphous WO$_{3-x}$ films, while high-temperature annealing under vacuum favors the formation of the more reduced WO$_2$ phase.

The NIR absorption coefficients of the WO$_{3-x}$ films, measured over the wavelength range 2480--992~nm and corresponding to sub-bandgap photon energies of approximately 0.50 -- 1.25~eV, are compared in Fig.~\ref{fig:absorption}. Pronounced differences are observed across the sample series, demonstrating the strong influence of the post-growth treatment on the sub-bandgap optical response. V-650 exhibits the highest, whereas N-650 and A-400 show the weakest absorption throughout the investigated range. The amorphous films display intermediate responses, with their absorption coefficients generally decreasing toward lower energies. These pronounced differences motivate the core-level spectroscopic investigation discussed below.

\begin{figure}[t]
    \centering
    \includegraphics[width=\linewidth]{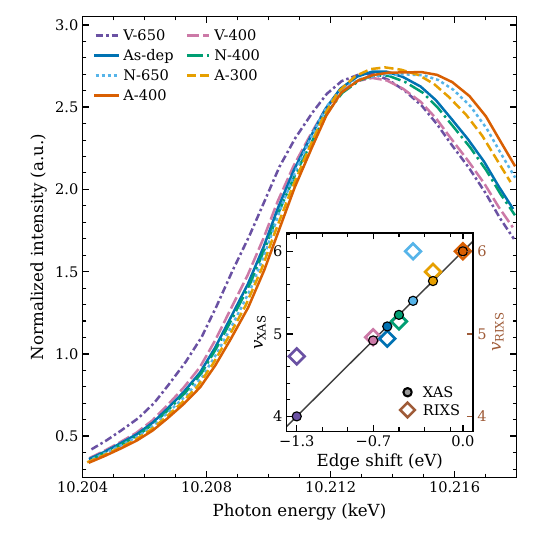}
    \caption{Normalized W $L_3$-edge XAS spectra of the seven WO$_{3-x}$ thin films. Inset: effective W valences derived from XAS (filled circles, left axis) and RIXS (open diamonds, right axis), plotted as a function of the XAS edge shift relative to A-400. The straight line represents the linear calibration defined in Eq.~(\ref{eq:RIXS_valence}), with nominal W valences of 4 and 6 assigned to V-650 and A-400, respectively.}
    \label{fig:XAS_valence}
\end{figure}

W $L_3$ edge XAS spectra of the WO$_{3-x}$ thin films are compared in Fig.~\ref{fig:XAS_valence}. A systematic energy shift of the absorption edge is observed across the sample series. In particular, V-650 exhibits the lowest edge energy, consistent with enhanced screening of the W \(2p_{3/2}\) core hole by an increased W \(5d\) electron density and a lower average W oxidation state compared to other samples. Chemical shifts therefore provide qualitative evidence for treatment-dependent variations in the W oxidation state associated with oxygen-vacancy formation.

Although WO$_2$ and WO$_3$ powders provide nominal W$^{4+}$ and W$^{6+}$ standards, respectively, the reference and thin-film spectra were acquired at different beamlines using different detection modes, preventing a direct comparison. We therefore used an internal calibration within the thin-film series. Based primarily on XRD, and further supported by the XAS chemical shifts and RIXS spectra discussed below, A-400 and V-650 were identified as the most oxidized and reduced samples, respectively, and adopted as nominal thin-film proxies for WO$_3$ and WO$_2$, with W valences of 6 and 4 assigned for the calibration. This assignment is further supported by the XAS edge shifts: the W $L_3$-edge separation between A-400 and V-650 is approximately 1.3~eV, in close agreement with the approximately 1.3~eV separation between the first-derivative peaks of the WO$_3$ and WO$_2$ reference spectra. The edge energies $E^s$ were extracted from fits to the positive peak in the first derivative of the XAS spectra. Assuming a linear relationship between the edge shift and the oxidation state of W over this range, the intermediate valences $v_\mathrm{XAS}^s$ are estimated using
\begin{equation}
v_\mathrm{XAS}^s = 6-2\frac{E^s-E^\mathrm{A\mbox{-}400}}{E^\mathrm{V\mbox{-}650}-E^\mathrm{A\mbox{-}400}}
\label{eq:RIXS_valence}
\end{equation}
as shown in the inset of Fig.~\ref{fig:XAS_valence} and reported in Table~\ref{table:oxidation_states}. The values assigned to V-650 and A-400 are fixed by this calibration, whereas those of the other films are inferred from their relative edge shifts.

\begin{figure}[t]
    \centering
    \includegraphics[width=\linewidth]{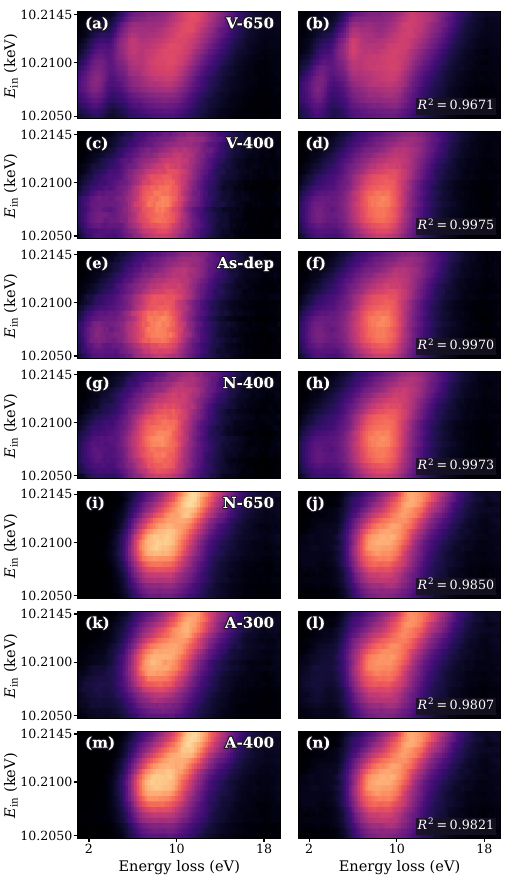}
    \caption{Experimental (left column) and reconstructed (right column) W $L_3$-edge RIXS maps of the seven WO$_{3-x}$ thin films. The reconstructed maps were obtained using the constrained NMF decomposition described in the text, with the spectral components and their relative weights shown in Fig.~\ref{fig:NMF_extracted_components}. The coefficient $R^2$, defined in Eq.~(\ref{eq:rixs_r2}), is reported for each reconstruction.}
    \label{fig:complete_heatmaps}
\end{figure}

RIXS maps across the W $L_3$ edge are shown in Fig.~\ref{fig:complete_heatmaps} for all seven samples. The RIXS maps share common excitation features but differ substantially in their relative intensities and resonance profiles. Two distinct major inelastic contributions are resolved at finite energy loss: features below 5~eV are assigned to crystal-field ($d$--$d$) excitations, whereas the broader structures extending up to 16~eV are attributed to ligand-to-metal charge-transfer (LMCT) excitations. The former involve transitions among states with predominantly W $5d$ character, while the latter involve electron transfer from states with predominantly O 2$p$ character to states with predominantly W 5$d$ character. A detailed description of the RIXS processes giving rise to $d$--$d$ and LMCT excitations can be found, for example, in Ref.~\cite{Degtev2026}.

The As-dep, N-400, and V-400 samples exhibit nearly identical RIXS maps, suggesting closely related electronic structures arising from similar degrees of structural disorder and reduction. Spectroscopically, they are distinguished by pronounced $d$--$d$ excitations and charge-transfer excitations resonating at relatively low ($\approx10.208$ keV) incident photon energy. In contrast, A-300, A-400, and N-650 exhibit RIXS maps that closely resemble that of the WO$_3$ reference. In these samples, $d$--$d$ transitions are very small or absent, while the resonance energy of LMCT excitations shifts toward higher incident photon energies. In addition, a second resonance emerges on the high-incident-energy side of the high-energy-loss feature. Owing to the small separation between the two resonances, they appear to merge into a single continuous resonant band. As expected, the RIXS maps of A-400 and V-650 closely resemble those of the WO$_3$ and WO$_2$ references, respectively.

\section{Data analysis and discussion}
\label{analysis}

\subsection{$d$--$d$ excitations}
\label{sec:Spectral_feature_assignment}

The low-energy feature extending up to 5 eV energy loss is attributed to local $d$--$d$ excitations at reduced tungsten centers (W$^{5+}$ or W$^{4+}$). Such excitations are absent for W$^{6+}$, whose nominal $5d^0$ configuration contains no occupied $5d$ states, and their intensity provides a qualitative measure of the number of localized W $5d$ electrons per site.

\begin{figure}[t]
    \centering
    \includegraphics[width=\linewidth]{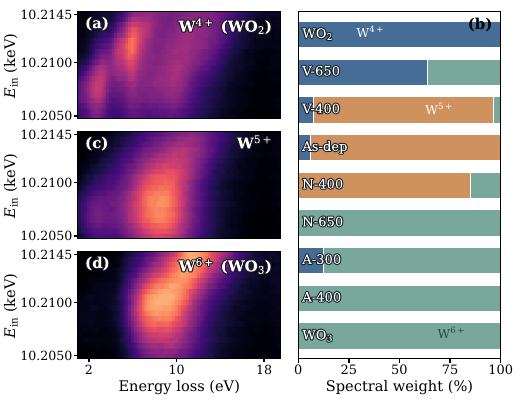}
    \caption{Spectral components and normalized spectral weights obtained from the constrained NMF decomposition of the W $L_3$-edge RIXS maps in Fig. \ref{fig:complete_heatmaps}. Panels (a) and (d) show the experimental RIXS maps of the WO$_2$ and WO$_3$ powder references, respectively, which were held fixed during the decomposition. Panel (c) shows the additional non-negative spectral component extracted from the dataset and tentatively associated with W$^{5+}$ environments. Panel (b) shows the relative spectral weights of the three components for each thin film.}
    \label{fig:NMF_extracted_components}
\end{figure}

Two main trends emerge. First, the relative low-energy intensity generally increases with reduction, consistent with the oxidation-state ordering inferred from XAS: annealing in air suppresses the $d$--$d$ response, whereas high-temperature vacuum annealing enhances it. Second, A-300 exhibits a stronger signal than N-650 despite being more oxidized. The strong suppression of the $d$--$d$ response in N-650, despite its XAS-inferred reduction, is consistent with increased electron delocalization. This comparison suggests that oxidation state alone does not account for the variation in low-energy W 5$d$ spectral weight and that structural order also plays a role.

\subsection{Reference-constrained decomposition of the RIXS maps}
\label{sec:Stoichiometry}

To better assess the evolution of W oxidation across the sample series, we decomposed the RIXS maps using WO$_2$ (Fig.~\ref{fig:NMF_extracted_components}(a)) and WO$_3$ (Fig.~\ref{fig:NMF_extracted_components}(d)) as representatives for W$^{4+}$ and W$^{6+}$ oxidation states, respectively, providing a reference basis from the measured powder maps. Each sample was initially modeled as a linear combination of these two spectra. However, this two-component model does not adequately reproduce several experimental maps, particularly those of As-dep, V-400, and N-400, for which $R^2$ values were 0.7932, 0.8142, and 0.8406, respectively; these results indicate that the spectral evolution cannot be captured by varying the relative contributions of the two end-members alone. We therefore introduced an additional component, tentatively associated with an intermediate W$^{5+}$ oxidation state, and extracted it directly from the dataset through constrained NMF. The reference spectra were held fixed, while the additional component and the relative weights were optimized in the fit to the RIXS maps of all samples simultaneously. The extracted RIXS map for the putative W$^{5+}$ component is shown in Fig.~\ref{fig:NMF_extracted_components}(c), while the weights of the W$^{4+}$, W$^{5+}$, and W$^{6+}$ contributions are summarized in Fig.~\ref{fig:NMF_extracted_components}(b). The three-component model substantially improves the reconstruction, yielding $R^2$ values close to unity for all samples. The largest improvements occur for As-dep, V-400, and N-400, whose values rise to 0.9970, 0.9975, and 0.9973, respectively. These results support the inclusion of a third spectral contribution, although the quality of the reconstruction alone does not establish its assignment to W$^{5+}$.

\begin{figure}[t]
    \centering
    \includegraphics[width=\linewidth]{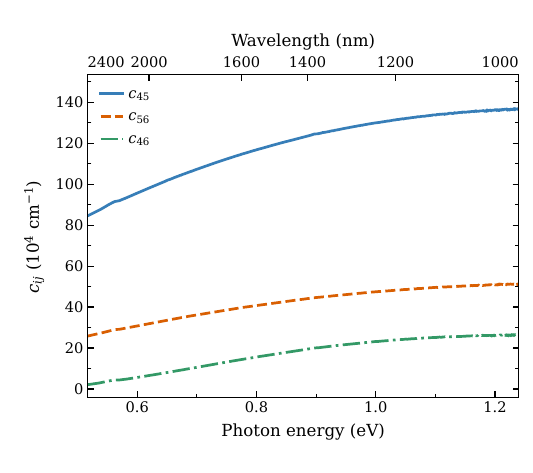}
    \caption{Energy (wavelength) dependence of the effective optical pair coefficients in Eq.~(\ref{eq:M3_model}), obtained by fitting the NIR absorption coefficients of the four amorphous films: $c_{45}$ (blue solid line), $c_{56}$ (orange dashed line), and $c_{46}$ (green dash-dotted line), associated with W$^{4+}$/W$^{5+}$, W$^{5+}$/W$^{6+}$, and W$^{4+}$/W$^{6+}$ pairs, respectively.}
    \label{Fig_pair_coefficients}
\end{figure}

V-650 is represented by approximately 64\% W$^{4+}$-like and 36\% W$^{6+}$-like weight, whereas A-400 is described entirely by the W$^{6+}$-like component. Among the amorphous films, the As-dep sample contains approximately 6\% W$^{4+}$-like weight, with the remaining 94\% assigned to the W$^{5+}$-like contribution. Vacuum annealing produces only minor changes, nitrogen annealing shifts spectral weight toward W$^{6+}$, and air annealing suppresses the W$^{5+}$-like component while increasing the W$^{6+}$ contribution. Under the assumption that the integrated W $L_3$ edge RIXS cross section does not vary strongly among the different localized W configurations, and since the $d$--$d$ response indicates predominantly localized excess electrons in these amorphous films, we interpret the normalized NMF weights as approximate relative populations of W$^{4+}$, W$^{5+}$, and W$^{6+}$ sites. In contrast, N-650 is described by 100\% W$^{6+}$-like spectral weight despite remaining oxygen deficient. This behavior may reflect the increased electron delocalization upon crystallization rather than nearly complete oxidation to W$^{6+}$; accordingly, the NMF coefficients of crystalline samples should be regarded primarily as spectral weights rather than quantitative valence fractions.

A useful comparison is provided by X-ray photoelectron spectroscopy (XPS), which is widely used to investigate W oxidation states. For amorphous WO$_{3-x}$, XPS studies report a W$^{5+}$ contribution at the onset of oxygen deficiency, whereas a substantial W$^{4+}$ component appears only for $x > 0.4$ and reaches its largest reported contribution near an O:W ratio of 2.5 \cite{Stolze_2002}. Quantitative comparison with RIXS is complicated by their different probing depths: XPS is predominantly surface sensitive, whereas the present RIXS measurements probe bulk electronic excitations. Nevertheless, the increased weight of reduced-tungsten-like contributions broadly follows the trends reported in XPS studies \cite{G.Leftheriotis_2001}.

For comparison with XAS, we define an effective valence parameter
\begin{equation}
v_{\mathrm{RIXS}}^s = 4f_4^s + 5f_5^s + 6f_6^s,
\end{equation}
where $f_4^s$, $f_5^s$, and $f_6^s$ are the normalized spectral weights of the W$^{4+}$, W$^{5+}$, and W$^{6+}$ contributions, respectively, obtained from the constrained NMF decomposition of the RIXS map of sample $s$. Table~\ref{table:oxidation_states} and the inset of Fig.~\ref{fig:XAS_valence} compare $v^s_{\mathrm{RIXS}}$ with the values obtained from XAS peak shifts, $v_{\mathrm{XAS}}^s$. Their differences, $\Delta v^s = v^s_{\mathrm{RIXS}}-v^s_{\mathrm{XAS}}$, are reported in Table~\ref{table:oxidation_states}. For all amorphous samples, the RIXS-derived effective valence agrees closely with the XAS estimate, with $|\Delta v^s | \leq 0.15$. Differences between the two estimates may reflect their distinct sensitivities to electronic structure, as well as the assumptions underlying each analysis. In particular, the local $d$--$d$ response can weaken upon electron delocalization without a corresponding change in average oxidation state. This provides a possible explanation for the discrepancy observed for N-650 ({$\Delta v^\mathrm{N\mbox{-}650} \approx 0.60$), whose RIXS spectrum becomes strongly W$^{6+}$-like upon crystallization, and V-650 ($\Delta v^\mathrm{V\mbox{-}650} \approx 0.73$). The positive sign of $\Delta v^s$ in both samples is consistent with this interpretation. It is tempting to interpret $\Delta v^s$ as a quantitative measure of the delocalized electron population, but we remain cautious about this interpretation given the assumptions underlying the model.

We next relate these spectral weights to the NIR absorption of the amorphous films.

\begin{table}[h!]
\caption{Comparison of the W valence estimated from the W $L_3$-edge XAS chemical shift ($v_{\mathrm{XAS}}$), the effective valence derived from the reference-constrained RIXS decomposition ($v_{\mathrm{RIXS}}$), and their difference.}
\label{table:oxidation_states}
\begin{ruledtabular}
\begin{tabular}{lccc}
Sample & $v_{\mathrm{XAS}}$ & $v_{\mathrm{RIXS}}$ & $\Delta v$ \\
\hline
V-650                   & 4.00 & 4.73 & 0.73 \\
V-400                   & 4.92 & 4.96 & 0.04 \\
As-dep                  & 5.09 & 4.94 & -0.15 \\
N-400                   & 5.23 & 5.15 & -0.08 \\
N-650                   & 5.40 & 6.00 & 0.60 \\
A-300                   & 5.64 & 5.75 & 0.11 \\
A-400                   & 6.00 & 6.00 & 0.00 \\
\end{tabular}
\end{ruledtabular}
\end{table}




\subsection{Correlation between RIXS-derived spectral components and NIR absorption}

The NMF-derived spectral weights were compared with optical absorption measurements. A-400, the most oxidized film with an electronic configuration close to 5$d^0$, exhibits the lowest NIR absorption, whereas samples with larger reduced-tungsten contributions, i.e., more electrons in the 5$d$ shell, generally absorb more strongly. For the amorphous films (As-dep, A-300, N-400, and V-400), this trend parallels the $d$--$d$ intensity in Fig.~\ref{fig:complete_heatmaps}, supporting an association between sub-bandgap absorption and localized electrons participating in small-polaron IVCT. To examine this relationship quantitatively, we modeled the absolute absorption coefficients as
\begin{equation}
\alpha^s(\lambda)= c_{45}(\lambda)f_4^sf_5^s
+ c_{56}(\lambda)f_5^sf_6^s
+ c_{46}(\lambda)f_4^sf_6^s,
\label{eq:M3_model}
\end{equation}
where the non-negative coefficients $c_{45}(\lambda)$, $c_{56}(\lambda)$, and $c_{46}(\lambda)$ describe wavelength-dependent effective optical strengths associated with the corresponding IVCT terms. The products $f_i^s f_j^s$ are used here as phenomenological proxies for the availability of site pairs with distinct valence. At each wavelength, the three coefficients were obtained by a non-negative least-squares fit to the four amorphous films. V-650, N-650, and A-400 were excluded from this optical fit because their crystalline structure may introduce mobile-carrier contributions not captured by this model. Rather, they are used to test whether the same coefficients describe the polycrystalline films.

The fitted coefficients are shown in Fig.~\ref{Fig_pair_coefficients}. Throughout the analyzed range, $c_{45}(\lambda)>c_{56}(\lambda)>c_{46}(\lambda)$. A-300 provides a particularly useful constraint because its W$^{5+}$ contribution is negligible within the constrained NMF decomposition. With $f_5=0$, a model containing only the $c_{45}(\lambda)f_4f_5$ and $c_{56}(\lambda)f_5f_6$ terms necessarily predicts zero absorption, whereas including $c_{46}(\lambda)f_4f_6$ accounts for the finite A-300 response. The model then closely reproduces the absorption coefficients of three samples (N-400, V-400 and As-dep) with the remaining two terms. Allowing a small increase in the weighted RIXS fitting error permits substantially improved NIR reconstructions for V-400 and As-dep; we nevertheless retain the RIXS-only decomposition so that the spectral weights are determined independently of the optical data.

Finally, we used the coefficients fitted to the amorphous films to reproduce the absorption coefficients of the polycrystalline samples. The model predicts zero absorption for N-650 and A-400 because both have purely W$^{6+}$-like RIXS weights [Fig.~\ref{fig:absorption}(b)], whereas a tiny residual absorption is instead observed experimentally. Here absorption may involve transitions from defect-related or conduction-band-derived states that are not captured by the localized-pair model~\cite{Wang-Janotti}. The model underestimates the absorption of V-650, particularly at long wavelengths, where free carrier absorption could contribute substantially. Overall, reduction enhances the NIR response, but structural order appears to influence how closely this response tracks the localized electronic states detected by RIXS.

\section{Conclusions}
\label{sec:Conclusions}

W $L_3$ edge RIXS reveals the evolution of localized $5d$ states and ligand-to-metal charge-transfer excitations in amorphous and crystalline WO$_{3-x}$ thin films. The $d$--$d$ spectral weight increases upon reduction but is strongly suppressed in crystalline N-650 despite its remaining oxygen deficiency, suggesting that both stoichiometry and structural order influence electron localization.

Constrained NMF shows that an additional component, tentatively associated with W$^{5+}$ environments, is needed to reproduce the spectra beyond simple superposition of the W$^{4+}$ and W$^{6+}$ references. For the amorphous films, the corresponding spectral weights provide approximate measures of the relative populations of W$^{4+}$, W$^{5+}$, and W$^{6+}$ environments under the assumptions discussed in Sec.~\ref{sec:Stoichiometry}. For crystalline samples, instead, these weights should primarily be regarded as spectral contributions, possibly reflecting the increased importance of electron delocalization.

For the amorphous films, the RIXS-derived spectral weights correlate with the NIR absorption, supporting an association between the sub-bandgap optical response and IVCT. Within the phenomenological pair-population model, the absorption cannot be described solely in terms of W$^{4+}$/W$^{5+}$ and W$^{5+}$/W$^{6+}$ contributions: a finite W$^{4+}$/W$^{6+}$ contribution is required to account for the absorption that persists when the W$^{5+}$ spectral weight becomes negligible. This requirement applies to the present phenomenological model; identifying the microscopic electronic process underlying this contribution will require further experimental evidence.

The same coefficients substantially underestimate the NIR absorption of V-650, indicating that the localized-pair model calibrated on the amorphous films is not directly transferable to the polycrystalline samples. Overall, these results show that the sub-bandgap optical response of WO$_{3-x}$ is governed by the interplay between oxygen deficiency, multiple W valences, electron localization, and structural order, and establish W $L_3$ edge RIXS as a sensitive probe of these effects.


\begin{acknowledgments}
The authors acknowledge funding from the Italian research project CANVAS, supported by the Italian Ministry of the Environment and Energy Security through the Research Fund for the Italian Electrical System (type-A call, G.U.R.I. No.~192, August 18, 2022); Project BEST-4U, funded under the PON Ricerca e Innovazione 2014--2020 programme (I.D.~ARS01\_00519); the Deutsche Forschungsgemeinschaft (DFG, German Research Foundation) via Project No.~277146847 (CRC 1238, project B03); and the European Union -- NextGenerationEU -- ``PNRR -- M4C2, investimento 1.1 -- Fondo PRIN 2022'' -- ``Superlattices of relativistic oxides'' (ID: 2022L28H97 and CUP D53D23002260006). The authors acknowledge the European Synchrotron Radiation Facility (ESRF) for provision of synchrotron radiation facilities under proposals MA6714 and MA5672 on beamlines ID20 and BM08 LISA-CRG, respectively. The data from the experiment conducted at ID20 (proposal MA6714) are available at \texttt{https://doi.org/10.15151/ESRF-ES-2010922857}.
\end{acknowledgments}

\bibliographystyle{apsrev4-2}
\bibliography{bibliography}

\end{document}